\documentclass[conference]{IEEEtran}
\usepackage{cite}
\usepackage{amsmath,amssymb,amsfonts}
\usepackage{algorithmic}
\usepackage{algorithm}
\usepackage{graphicx}
\usepackage{booktabs}
\usepackage{textcomp}
\usepackage{xcolor}
\usepackage{url}

\begin{document}

\title{Reducing Communication and Comparisons
in Block Nested-Loop Join}

\author{\IEEEauthorblockN{Arian Dehnavizadeh Zardoshti}
\IEEEauthorblockA{\textit{Department of Computer Science} \\
\textit{University of California, Los Angeles}\\
Los Angeles, CA, USA \\
ariandehnavi@ucla.edu}
\and
\IEEEauthorblockN{Shiva Jahangiri}
\IEEEauthorblockA{\textit{Department of Computer Science and Engineering} \\
\textit{Santa Clara University}\\
Santa Clara, CA, USA \\
sjahangiri@scu.edu}
}

\maketitle

\begin{abstract}
Database management systems (DBMSs) use block nested-loop join (BNLJ) as a general fallback for arbitrary predicates when a specialized join algorithm or suitable index is unavailable. Although BNLJ is commonly modeled by its I/O cost, its runtime can be dominated by the product of the input cardinalities. This paper studies two complementary optimizations. At the cluster level, matrix distribution partially replicates both inputs and is compared with broadcasting the outer relation. At the worker level, Sorted-BNLJ sorts each resident outer block and independently sorts each inner frame during its first scan. For predicates that define monotone key ranges, it uses the ordered inner tuples to search for candidate ranges in the outer block, avoiding an exhaustive Cartesian sweep. Frame-local sorting requires no external merge pass, and the conventional sweep remains available for unsupported predicates. At the base input ratio, the best matrix reduces logical input delivery over broadcast by 24\% on 16 workers and 56\% on 64. In our synthetic equality workload on 16 workers, conventional BNLJ performs 670 to 911 times as many comparison-oriented operations as the Sorted-BNLJ estimate, while counted points are 9\% to 12\% below that estimate. We validate the models with counted simulation and separate reference implementations.
\end{abstract}


\section{Introduction}\label{sec:intro}
Database management systems (DBMSs) use joins to combine related tuples from different inputs. Block nested-loop join (BNLJ) is their general-purpose fallback for arbitrary predicates when a hash join, specialized non-equi join, or suitable index is unavailable or unsuitable. We use the smaller relation $R$ as the outer input and the larger relation $S$ as the inner input, since this ordering generally reduces scans of $S$. BNLJ loads a memory-sized block of $R$, scans $S$, and evaluates every tuple pair, performing $n_R \times n_S$ predicate evaluations for tuple counts $n_R$ and $n_S$.

Increasing BNLJ's memory budget allows each block to hold more of $R$, reducing the number of scans of $S$ and the associated I/O. It does not, however, reduce the number of predicate evaluations: every tuple of $R$ is still compared with every tuple of $S$. This limitation matters when comparison work, rather than I/O, dominates runtime. Distributed plans introduce a separate cost. Broadcasting $R$ sends the complete outer relation to every worker, which can cause unnecessary communication as the cluster grows.

We address these costs at two independent levels. At the cluster level, we adapt matrix partitioning, an established symmetric fragment-and-replicate technique for distributed theta joins~\cite{stamos93,okcan11}, to BNLJ processing and compare it with broadcast. The workers form a logical matrix: $R$ is partitioned across its rows and $S$ across its columns. Every tuple pair consequently meets at exactly one worker, while suitable matrix shapes require less replication than broadcast.

At the worker level, Sorted-BNLJ targets predicates whose matches form selective monotone key ranges, including equality, inequality, and band predicates. It sorts each memory-resident block of $R$. During the first scan of $S$, it independently sorts each inner frame and stores the frame in that order for later outer blocks. For every tuple of a sorted inner frame, binary searches locate its candidate range in the current outer block; subsequent searches within the frame start at the preceding lower bound. Only tuples in the resulting range require further examination. Frames remain independent rather than being merged into one globally sorted run, so the method preserves BNLJ's bounded block-and-frame execution and adds no external merge pass. Predicates without monotone bounds use the conventional pairwise sweep.

This paper makes three contributions. First, it develops a BNLJ-specific cost analysis of broadcast and matrix distribution, including logical input delivery, local inner scans, and predicate-evaluation costs. Matrix partitioning is established prior work; our contribution is its analysis in the context of distributed BNLJ. Second, it presents Sorted-BNLJ, which combines in-memory sorting of each outer block with frame-local sorting of the inner relation and suffix-restricted range searches. This organization avoids a global sort and merge, overlaps the first probe with inner-relation materialization, and retains the conventional sweep for unsupported predicates. Third, it validates the models and join results through counted simulation and separate reference implementations. In the synthetic equality workload, increasing memory leaves BNLJ's comparisons unchanged, whereas the Sorted-BNLJ estimate falls from 310 million comparison-oriented operations at a 10\% budget to 49 million when the outer relation fits in one block.

\section{Background}
\label{sec:background}

A join combines tuples from two relations according to a predicate. An equi-join contains an equality condition and can usually be evaluated with a hash join or a conventional sort-merge join. A theta join permits other comparison operators, such as $<$, $>$, or a bounded distance between two values. Some theta predicates expose an ordering that an operator can exploit. For example, the band predicate $|r.k-s.k|\leq w$ restricts the matches of $s$ to the interval $[s.k-w,s.k+w]$ in a relation sorted on $k$. Other predicates do not map their matches to a contiguous range on a sortable key. BNLJ remains a general fallback because it evaluates the predicate directly and therefore does not depend on a particular predicate form~\cite{graefe93,mishra92}.

We distinguish relation size from tuple cardinality throughout the analysis. The symbols $|R|$ and $|S|$ denote the numbers of storage frames occupied by the two relations, whereas $n_R$ and $n_S$ denote their numbers of tuples. A frame is the unit of memory allocation and I/O and is 32\,KiB in our setting. An operator with a budget of $M$ frames reserves one frame for input and one for output, leaving $M-2$ frames for tuples from $R$. The tuples held in those frames form an outer block. BNLJ processes one such block at a time and scans the materialized inner relation $S$ for every block.

In a distributed plan, data distribution determines which tuple pairs are processed by each worker. A broadcast exchange sends the complete outer relation $R$ to every worker while partitioning $S$ among them. Matrix partitioning instead fragments and partially replicates both inputs across a logical grid of workers. These exchanges determine communication volume, per-worker input sizes, and the number of local passes, but the local join algorithm determines how candidate pairs are evaluated. This separation allows the data-distribution and worker-level optimizations studied in this paper to be analyzed independently and then combined.

\section{Related Work}
\label{sec:related}

General studies establish the cost trade-offs among nested-loop, sort-merge, and hash joins~\cite{mishra92,graefe93}. Shapiro studies the effect of memory~\cite{shapiro86}, and Haas et al. derive detailed costs and buffer allocations~\cite{haas97}. These works characterize nested-loop join as the general alternative when specialized methods do not apply. We further separate data movement and rereading from predicate evaluation.

Prior BNLJ optimization primarily targets storage. Roh et al. reduce writes to extend SSD lifetime~\cite{roh17}; Sorted-BNLJ instead targets local predicate work while retaining conventional BNLJ as its fallback.

The closest algorithmic work concerns ordered non-equijoins. DeWitt et al. compare sort-merge and partitioned band joins~\cite{dewitt91}, while Lu and Tan study input selection and buffer allocation~\cite{lutan95}. IEJoin uses sorted arrays, permutations, and bit arrays for inequality predicates~\cite{khayyat15}; parallel sort-merge join uses independently sorted runs on multicore hardware~\cite{albutiu12}. Sorted-BNLJ applies ordering within BNLJ's block-at-a-time structure by sorting each inner frame and resident outer block, with an ordinary-sweep fallback.

Distributed join work determines where tuple pairs meet. Symmetric fragment-and-replicate uses a two-dimensional worker arrangement~\cite{stamos93}; Shares controls replication through hash-bucket shares~\cite{afrati10}; and 1-Bucket-Theta assigns Cartesian-product regions to workers~\cite{okcan11}. Li et al. recursively partition band-join space to balance load and duplication~\cite{li20}. We analyze this established matrix direction for BNLJ relative to broadcast and combine it with Sorted-BNLJ locally.

\section{Cost Analysis}

In this section, we separate the cost of BNLJ into two layers. The distribution layer determines how much data is transferred and how much of each input reaches a worker. The local-processing layer determines how often that data is read and how many predicate evaluations are performed. Let $M$ be a worker's memory budget in frames. After reserving one input frame and one output frame, $B=M-2$ frames remain for an outer block. We assume balanced fragments; under skew, the most heavily loaded worker determines completion time.

\subsection{Data Distribution}
\label{sec:grid}
\begin{figure}[t]
\centering
\includegraphics[width=\columnwidth]{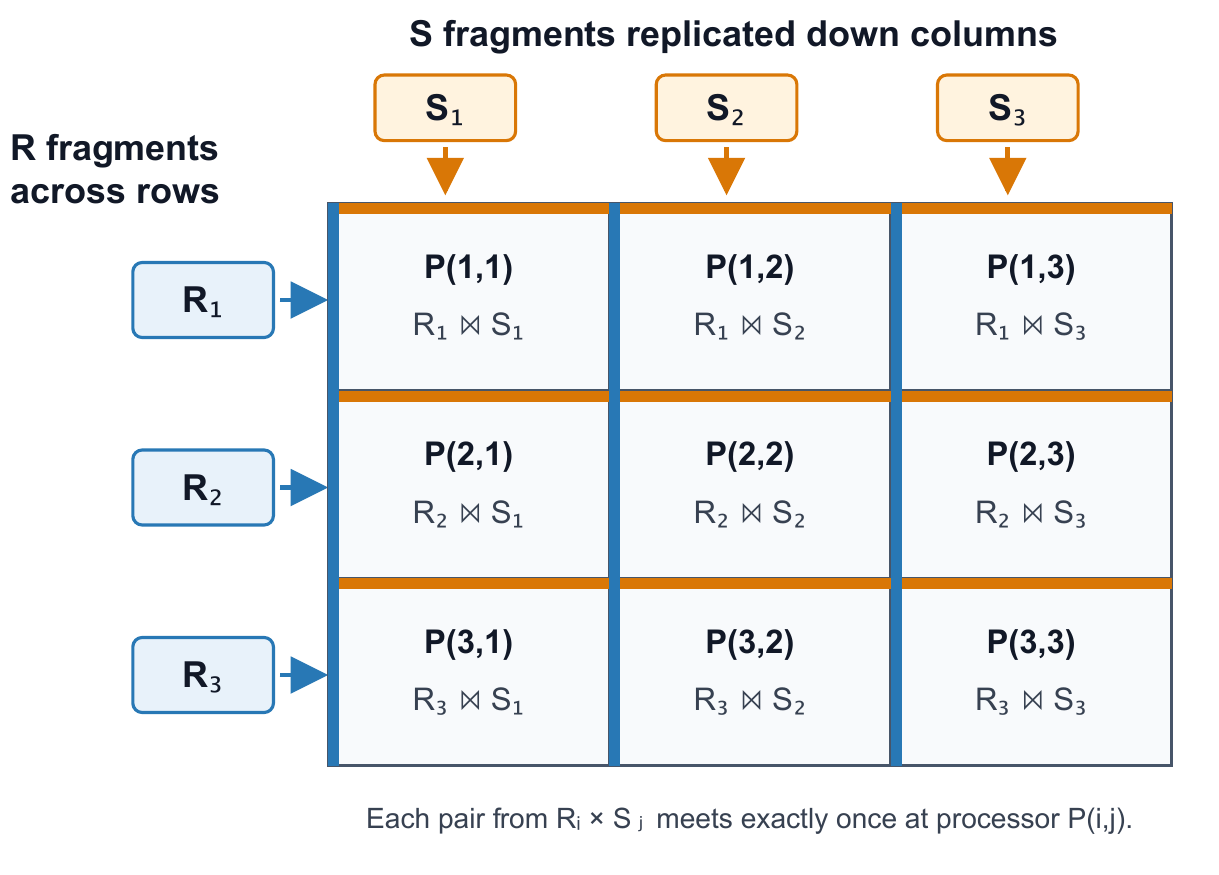}
\caption{Matrix distribution on nine workers. Fragment $R_i$ is replicated across row $i$, fragment $S_j$ is replicated down column $j$, and worker $P_{i,j}$ evaluates $R_i \bowtie S_j$.}
\label{fig:matrix}
\end{figure}

Matrix distribution arranges the $N$ workers as an $I \times J$ grid, where $I \times J=N$. Relation $R$ is split into $I$ row fragments and $S$ into $J$ column fragments. Worker $(i,j)$ receives $R_i$ and $S_j$, as shown in Figure~\ref{fig:matrix}. Thus every pair $(r,s)$ meets at exactly one worker. Broadcast is the boundary case $I=1$ and $J=N$: every worker receives $R$ and one fragment of $S$.

Under balanced partitioning, each worker receives $|R|/I$ frames from $R$ and $|S|/J$ frames from $S$. We assume both inputs initially reside outside the worker cluster---not necessarily in external storage---so every copy delivered to a worker counts toward the logical input-delivery volume. This metric measures aggregate bytes delivered rather than physical network traffic, which may differ with locality, multicast, or compression. Since each $R$ fragment is sent to $J$ workers and each $S$ fragment to $I$ workers, the volume is
\begin{equation}
V(I,J)=J \times |R|+I \times |S|
\label{eq:copies}
\end{equation}
If the inputs already reside on the workers and row and column assignments are chosen to include each tuple's current worker, one destination retains each tuple. The logical delivery then falls to $V(I,J)-|R|-|S|$, or $(J-1) \times |R|+(I-1) \times |S|$. Under this alignment, the reduction is constant across shapes, so their ranking is unchanged. Treating $I$ and $J$ as continuous variables subject to $I \times J=N$, the optimum satisfies
\begin{equation}
\frac{I}{J}=\frac{|R|}{|S|}
\label{eq:shape}
\end{equation}
Equation~\ref{eq:shape} guides the search, but the plan evaluates Equation~\ref{eq:copies} for every feasible factor pair and chooses the minimum. Equal-size inputs favor a square grid. As $S$ becomes larger than $R$, the grid uses fewer rows and more columns, eventually reaching broadcast.

A worker can hold $B$ of its $|R|/I$ outer frames at a time. It therefore processes
\begin{equation}
P_I=\left\lceil\frac{|R|}{I \times B}\right\rceil
\label{eq:gridpasses}
\end{equation}
outer blocks and scans its $|S|/J$-frame inner fragment once per block. Across the cluster, the inner scans read $N \times P_I \times |S|/J=I \times P_I \times |S|$ frames. Ignoring the ceiling, this becomes $(|R| \times |S|)/B$ for every grid shape. More rows reduce the number of blocks per worker but create proportionally more copies of $S$.

Distribution also does not change the total work of the conventional pairwise sweep. Every pair is assigned once, so the cluster performs $n_R \times n_S$ predicate evaluations and each balanced worker performs $(n_R \times n_S)/N$. Matrix shape can therefore reduce communication and redistribute I/O, but it cannot reduce the number of predicate evaluations. That reduction must come from the local join algorithm.

\subsection{Local Join Processing}
\subsubsection{Conventional BNLJ}
We now analyze one worker, using $R$ and $S$ for its local fragments. Conventional BNLJ first materializes $S$. It then repeatedly loads at most $B$ frames of $R$ and scans all of $S$, producing
\begin{equation}
P=\left\lceil\frac{|R|}{B}\right\rceil
\label{eq:basepasses}
\end{equation}

outer blocks and $P$ complete scans of the inner run. Counting one read of $R$, the materialization write, and those scans gives
\begin{equation}
\mathrm{I/O}_{\mathrm{BNLJ}} = |R|+|S|+P \times |S|
\label{eq:baseio}
\end{equation}
This convention excludes upstream reads and output writes because they are common to both algorithms. Increasing memory can reduce $P$ and the number of inner scans, but not the number of predicate evaluations:
\begin{equation}
\mathrm{comparisons}_{\mathrm{BNLJ}}=n_R \times n_S
\label{eq:basecmp}
\end{equation}
\subsubsection{Sorted-BNLJ}
\label{sec:design}
Sorted-BNLJ retains the outer-block loop but replaces the exhaustive sweep when the predicate maps each inner tuple to an interval in $R$ whose lower bound is nondecreasing in the order of $S$. It sorts pointers to the resident tuples of each outer block. During the first probe, it independently sorts the tuples of each incoming frame of $S$ and writes that frame to a disk-backed run file denoted by $S_{run}$. Thus, each stored frame is internally sorted, but frames in $S_{run}$ are not globally ordered. Later outer blocks scan this run file and reuse the frame-local orders. Because the lower bounds are nondecreasing within a frame, a search need not revisit positions preceding the bound found for the previous tuple.

\begin{algorithm}[t]
\caption{Sorted-BNLJ}
\label{alg:sbnlj}
\begin{algorithmic}[1]
\STATE $firstScan \leftarrow true$; $S_{run} \leftarrow$ empty disk-backed run file
\FOR{each block $R_b$ of at most $B$ frames from $R$}
  \STATE sort pointers to tuples in $R_b$ by join key
  \STATE $source \leftarrow \operatorname{ifelse}(firstScan,S,S_{run})$
  \FOR{each frame $S_f$ from $source$}
    \IF{$firstScan$}
      \STATE sort pointers to tuples in $S_f$; write $S_f$ in that order to $S_{run}$
    \ENDIF
    \STATE $start \leftarrow 0$
    \FOR{each tuple $s$ in $S_f$, in nondecreasing key order}
      \STATE $low \leftarrow \textsc{LowerBound}(R_b,lo(s),start)$
      \STATE $high \leftarrow \textsc{UpperBound}(R_b,hi(s),low)$
      \STATE emit $(r,s)$ for each $r\in R_b[low..high)$ satisfying $\theta(r,s)$
      \STATE $start \leftarrow low$
    \ENDFOR
  \ENDFOR
  \STATE $firstScan \leftarrow false$
\ENDFOR
\end{algorithmic}
\end{algorithm}

Here, $\operatorname{ifelse}(c,x,y)$ returns $x$ when $c$ is true and $y$ otherwise. For a closed interval, $lo(s)$ and $hi(s)$ are its inclusive bounds in $R_b$, and \textsc{UpperBound} returns the first position after $hi(s)$. Equality uses $lo(s)=hi(s)=s.k$, while a band predicate uses $lo(s)=s.k-w$ and $hi(s)=s.k+w$. Open-ended or strict inequalities use the corresponding bound operation. The next search begins at the previous $low$, not $low+1$, because consecutive tuples of $S$ can have the same key. The position resets at every frame boundary because frames are sorted independently. Duplicate keys in $R$ are supported because the bounds span the complete equal-key range. The searches return exactly the tuples in the derived interval, and the residual predicate filters that interval; visiting every outer block and inner frame therefore emits each qualifying pair exactly once. Algorithm~\ref{alg:sbnlj} shows this ordered-range path; without a monotone lower bound, the operator skips sorting and uses the conventional pairwise sweep.

\textit{I/O cost.} Sorted-BNLJ probes the first outer block while creating $S_{run}$, so that probe does not require a separate read of the run. The write costs $|S|$ frame operations, and the remaining $P-1$ outer blocks each read $|S|$ frames. Under the convention used above,
\begin{equation}
\mathrm{I/O}_{\mathrm{Sorted}}=|R|+|S|+(P-1)\times|S|=|R|+P\times|S|
\label{eq:sbio}
\end{equation}
Compared with Equation~\ref{eq:baseio}, this organization saves one read of $S$ by overlapping the first probe with materialization. This saving comes from pipelining rather than sorting and could also be obtained by a similarly pipelined conventional BNLJ. Sorting each frame in memory adds no I/O or merge pass. Because the frames are not globally ordered, every outer block must still visit every frame of $S$.

\textit{Comparison cost.} We use a unit-cost model in which a sorting comparison, search comparison, and candidate examination each count as one operation; their actual CPU costs may differ. Let $\mathit{comp\_cost}$ estimate this comparison-oriented work, $n_{S,f}$ be the tuples in frame $f$ of $S$, $n_{R,q}$ those in outer block $q$, $n_{R,\max}$ the maximum in any block, and $K$ the candidate pairs examined after range discovery. We estimate
\begin{align}
\mathit{comp\_cost} \approx {}&\sum_{f=1}^{|S|} n_{S,f}\times\log_2 n_{S,f}
+\sum_{q=1}^{P} n_{R,q}\times\log_2 n_{R,q} \nonumber\\
&+2\times P\times n_S\times
 \left\lceil\log_2(n_{R,\max}+1)\right\rceil+K
\label{eq:sbcmp}
\end{align}
The first term sorts each frame of $S$ once, and the second sorts each outer block once. Their $n\log_2 n$ form is a machine-independent approximation; the exact cost depends on the sorting implementation. The third term bounds the range searches. For each of the $P$ outer blocks, all $n_S$ inner tuples perform two searches of at most $\lceil\log_2(n_{R,\max}+1)\rceil$ comparisons, giving $2\times P\times n_S$. Counted searches can be lower because all but the first tuple in a sorted frame search only the suffix beginning at the preceding lower bound. The final term counts candidate-pair examinations rather than search or sorting comparisons. For equality, $K$ is the output cardinality; for band and inequality predicates, it may approach $n_R\times n_S$, leaving little reduction over a Cartesian sweep.

When $R$ fits in one block, $P=1$: the streaming algorithm writes $S_{run}$ but never reads it. An implementation that knows no further outer block exists can omit this write. With less memory, both the run scan and binary searches repeat for each additional block. Equation~\ref{eq:sbcmp} estimates operation counts rather than elapsed time and excludes cache effects and output materialization. Output-heavy predicates can therefore reduce the practical benefit. The usable block capacity must also account for the pointer arrays used to sort $R_b$ and $S_f$. The sorting terms can be replaced by the cost of a data-specific method such as radix sort.

\section{Experiments}
\label{sec:simulator}
We compare analytical predictions with counted simulation. The simulator runs the algorithms on generated data while recording delivered frames, frame accesses, and comparison-oriented operations; separate reference implementations verify the join results. It has one component for each layer of the analysis.

\begin{figure*}[t]
\centering
\includegraphics[width=0.8\textwidth]{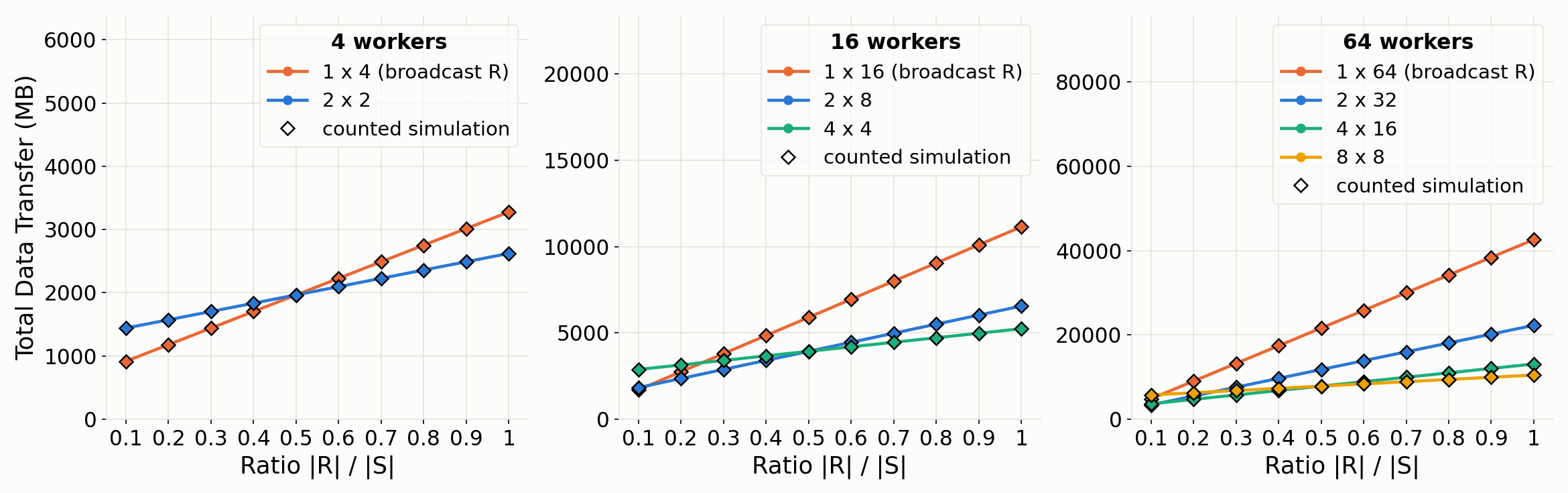}
\caption{Logical input-delivery volume in decimal MB as $|R|/|S|$ varies. Lines show Equation~\ref{eq:copies}; diamonds show counted simulation.}
\label{fig:transfer}
\end{figure*}

\subsection{Distribution Simulator}
The distribution simulator models $N$ workers in a grid $I \times J$, broadcast being $1 \times N$. Its analytical part evaluates $V(I,J)$ of Equation~\ref{eq:copies}, $P_I$ of Equation~\ref{eq:gridpasses}, and the local cost model on fragments of $|R|/I$ and $|S|/J$ frames. Its counted simulation assigns every tuple a logical row or column uniformly at random, delivers each tuple of $R$ across its row and each tuple of $S$ down its column, and counts every delivered frame because both inputs initially reside outside the worker cluster. It reports cluster totals and the cost of the most heavily loaded worker, whose fragments slightly exceed the balanced sizes because assignments are random. Every shape must reproduce the oracle's matches, verifying that every pair meets at exactly one worker.

\subsection{Local Join Simulator}
The local join simulator models one worker with budget $M$, $B = M - 2$, a supported predicate, a key domain, and pointer bytes per tuple. Its analytical part evaluates Equations~\ref{eq:basepasses}--\ref{eq:basecmp} for BNLJ and Equations~\ref{eq:sbio} and \ref{eq:sbcmp} for Sorted-BNLJ, using $n \log_2 n$ per sort, $\lceil \log_2(n_{R,\max}+1) \rceil$ per search, and $K$ candidate examinations.

Data are generated, since only the join keys determine the counts. $R$ receives $n_R$ distinct keys drawn from a domain of $10 \times n_R$ keys in random arrival order, so outer blocks are cut from an unordered stream, and $S$ receives $n_S$ keys uniformly from the same domain. Under equality, an inner tuple therefore matches with probability 0.1 and output averages $0.1 \times n_S$ pairs. Distinct keys in $R$ control experimental selectivity and are not an algorithmic restriction. The counted implementation follows Algorithm~\ref{alg:sbnlj}.

Four checks guard the simulator: an oracle using the library's sort and search must reproduce every match count; a plain-loop implementation of Algorithm~\ref{alg:sbnlj} must agree with the vectorized one operation for operation; counted frames must equal Equations~\ref{eq:baseio} and \ref{eq:sbio}; and sort, search, and candidate counts are recorded separately for comparison with the corresponding terms of Equation~\ref{eq:sbcmp}.

\subsection{Settings}
\label{sec:settings}
$S$ contains $n_S=1{,}000{,}000$ tuples in $|S|=20{,}000$ 32\,KiB frames, with 50 tuples per frame. Logical input delivery is reported in decimal MB. Because $|R|\leq|S|$, we test $|R|/|S|=0.1,0.2,\ldots,1.0$ on 4, 16, and 64 workers and every factor pair $I\times J$ with $I\leq J$. At the base ratio 0.3, $R$ has 300{,}000 tuples in 6{,}000 frames and expected equality output $0.1\times n_S$. Equality gives predictable selectivity for validation, although production would normally use hash join. The budget spans 10\%--100\% of global $|R|$ plus two reserved frames. At the base ratio, $M$ ranges from 602 to 6{,}002 frames and $P$ decreases from 10 to 1. Cluster experiments give each worker the fixed 10\% budget for the current global $R$. Results use one fixed dataset rather than repeated trials.

\begin{figure*}[t]
\centering
\includegraphics[width=0.8\textwidth]{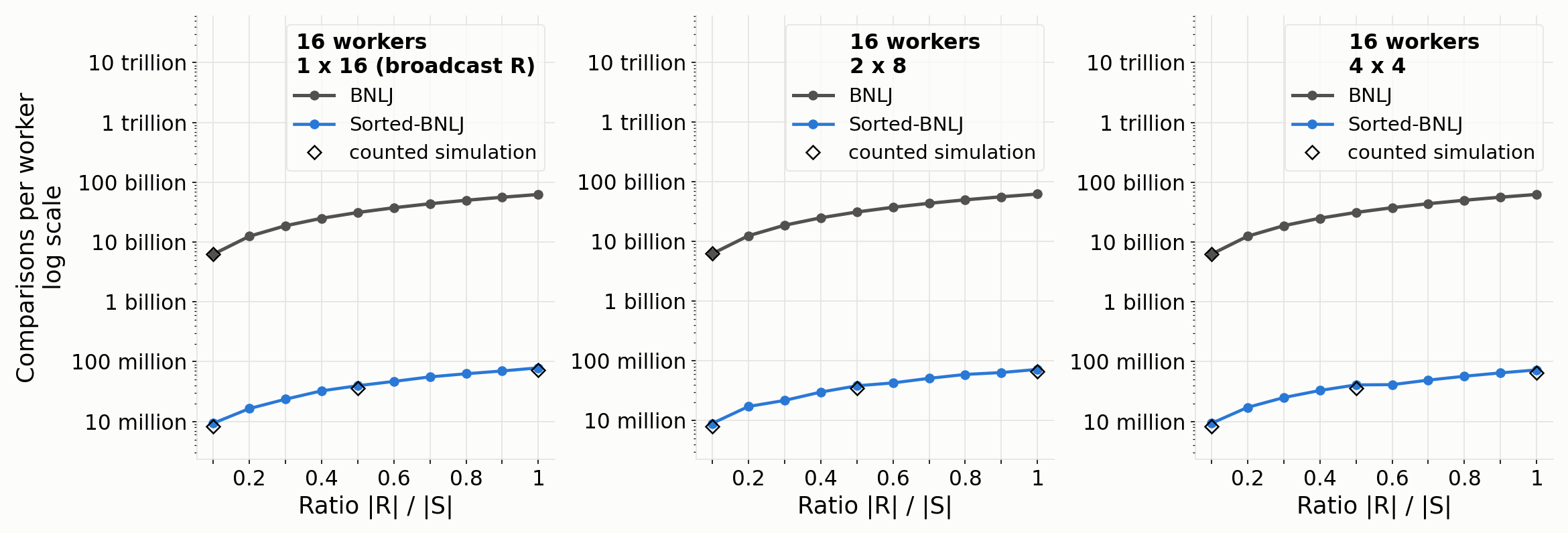}
\caption{Per-worker comparisons on 16 workers (log scale). Lines show estimates; diamonds show counted simulation at ratios 0.1, 0.5, and 1.0.}
\label{fig:comparisons}
\end{figure*}
\subsection{Experiment 1: Data Distribution}
\label{sec:results}
The goal of this experiment is to determine how the worker count and the input-size ratio $|R|/|S|$ affect the communication-minimizing distribution, and when matrix distribution is preferable to broadcast. Figure~\ref{fig:transfer} shows how the relative sizes of $R$ and $S$ determine the distribution with the lowest communication cost. In broadcast, $R$ is sent to all $N$ workers, while $S$ is partitioned so that the cluster receives one complete copy of $S$. Its transfer cost is therefore $N \times |R|+|S|$. In an $I \times J$ matrix, the cluster receives $J$ complete copies of $R$ and $I$ complete copies of $S$, resulting in $J \times |R|+I \times |S|$. Moving toward a square matrix reduces replication of $R$ but increases replication of $S$, and is beneficial only when the former saving offsets the latter cost.

The crossover points in the figure expose this trade-off. With four workers, broadcast is best below a ratio of 0.5, ties $2 \times 2$ at 0.5, and loses above it. With 16 workers, broadcast is best only at 0.1, $2 \times 8$ is best from 0.2 through 0.4, and $4 \times 4$ is best from 0.6 through 1; the latter two tie at 0.5. With 64 workers, broadcast is no longer best in the tested range: $2 \times 32$ wins at 0.1, $4 \times 16$ from 0.2 through 0.4, and $8 \times 8$ from 0.6 through 1, with another tie at 0.5. These transitions agree with Equation~\ref{eq:shape}: as $R$ approaches $S$ in size, the minimizing grid moves from a rectangle with few rows toward a square.

The savings also grow with the cluster. At the base ratio of 0.3, the best shape delivers 2{,}884\,MB on 16 workers instead of broadcast's 3{,}801\,MB, a 24\% reduction. On 64 workers it delivers 5{,}767\,MB instead of 13{,}238\,MB, a 56\% reduction. At equal input sizes, the square grid uses 47\% of broadcast's logical delivery on 16 workers and 25\% on 64. Broadcast creates $N$ copies of $R$, whereas a square grid creates only $\sqrt{N}$ copies of each input. Counted volumes differ from the formula by less than 0.1\%. Thus, broadcast is competitive only when $R$ is sufficiently small, rectangular matrices suit moderately skewed inputs, and square matrices suit similarly sized inputs. If assignments preserve one local copy per tuple, delivery decreases by the byte volume represented by $|R|+|S|$ frames without changing the ranking.

\subsection{Experiment 2: Sorted-BNLJ}
The goal of this experiment is to determine how effectively Sorted-BNLJ reduces local comparison-oriented work in the controlled equality workload, how the reduction changes with the input-size ratio and memory budget, and how closely the analytical estimate predicts counted simulation. It also examines whether the matrix shape selected for communication materially affects local join work.

Figure~\ref{fig:comparisons} reports comparison-oriented operations for the most heavily loaded worker on a 16-worker cluster. Conventional BNLJ evaluates every assigned tuple pair, so its cluster-wide comparison count remains $n_R \times n_S$, independent of matrix shape. Sorted-BNLJ replaces this exhaustive sweep with sorting, bounded searches, and candidate-range examination. In this synthetic equality workload, BNLJ performs 670 to 911 times as many operations as the Sorted-BNLJ estimate. These ratios compare modeled operation counts, whose CPU costs need not be equal; they are not runtime speedups.

At the counted ratios, simulation is 9\% to 12\% below the analytical estimate. Equation~\ref{eq:sbcmp} charges two searches over the maximum outer-block size for every tuple of $S$, whereas subsequent tuples in a sorted frame search shorter suffixes. The $n \times \log_2 n$ sorting terms are approximations and also exceed the comparisons made by the sorting implementation in these runs.

Matrix shape changes the Sorted-BNLJ operation count by less than 20\%. Adding rows reduces each worker's outer fragment and the number of outer blocks, but it also replicates $S$ across more rows. These effects largely offset each other. The remaining differences arise from the ceiling in the number of outer blocks, the logarithmic dependence of binary search on block size, and load imbalance. The distribution shape can therefore be selected primarily using Experiment 1 without substantially increasing local operation counts.

We use the two budget endpoints to study memory sensitivity. At the base ratio on one worker, conventional BNLJ performs 300 billion comparisons at both endpoints because block size does not change the number of tuple pairs. At the 10\% budget, the Sorted-BNLJ estimate is 310 million operations and counted simulation records 284 million, making the BNLJ count 967 and approximately 1{,}056 times larger, respectively. When $R$ fits in one block, the estimate falls to 49 million and the BNLJ count is 6{,}098 times larger. More memory reduces repeated range searches.

Our implementation organization also saves one read by probing the first outer block while materializing $S_{run}$. At the 10\% budget, it performs 206{,}000 frame operations versus 226{,}000 for the materialize-then-probe baseline, a difference of exactly one 20{,}000-frame read of $S$. This is a pipelining benefit, not an intrinsic consequence of sorting; a similarly pipelined conventional BNLJ could obtain it. When $R$ fits in one block, $S_{run}$ is written but never read.

The experiment therefore demonstrates that memory affects the two algorithms differently. For conventional BNLJ, additional memory reduces inner scans but leaves the dominant comparison count unchanged. For Sorted-BNLJ, it reduces repeated range searches; the pipelined organization separately saves one inner read. Sorted-BNLJ thus makes additional memory useful for reducing modeled local computation, while matrix distribution independently addresses logical input delivery.

\section{Conclusion and Future Work}
\label{sec:conclusion}
This work examined two major costs of distributed BNLJ. Matrix distribution reduces logical input delivery when broadcasting the outer relation becomes expensive, although the best shape depends on the input sizes. Sorted-BNLJ sorts each outer block and inner frame and searches only candidate ranges. In our synthetic equality workload on 16 workers, conventional BNLJ performed 670 to 911 times as many modeled comparison-oriented operations as the Sorted-BNLJ estimate, and simulation at the counted points was 9\% to 12\% below that estimate. These operation-count reductions are not measured runtime speedups.

Our future work is to evaluate runtime in a database system, including output materialization, skew, and non-equality predicates against specialized joins. We also plan to develop a memory-adaptive BNLJ that responds to changing memory availability and to study load-aware partitioning.

\section*{Acknowledgment}
This work was supported in part by the U.S. National Science Foundation (NSF) under Grant No. CNS-2451771 and by the NSF Research Experiences for Undergraduates (REU) program under Grant No. CCF-2621730.

\bibliographystyle{IEEEtran}

\end{document}